\documentclass{aa}

\usepackage{graphicx}
\usepackage{txfonts}
\usepackage{lipsum}
\usepackage{subcaption}
\usepackage{lscape}
\usepackage{placeins}

\begin{document}

   \title{The difficulty of collisional compression of dust aggregates}
\titlerunning{Collisional compression of dust aggregates}
\authorrunning{Kataoka et al.}

   \subtitle{An energetic view based on compaction work}

   \author{Akimasa Kataoka\inst{1,2}\corrauth{aki.kataoka.astro@gmail.com}
        \and Misako Tatsuuma\inst{3,4}
        \and Taichi K. Watanabe\inst{2,1}
        \and Naoya Kitade\inst{2,1}
        \and Takahiro Ueda\inst{1}
        \and Yukihiko Hasegawa\inst{1}
        \and Koji Wada \inst{5}
        \and Hidekazu Tanaka\inst{6}
        }

   \institute{National Astronomical Observatory of Japan, 2-21-1 Osawa, Mitaka, Tokyo 181-8588, Japan
   \and Astronomical Science Program, The Graduate University for Advanced Studies (SOKENDAI), 2-21-1 Osawa, Mitaka, Tokyo 181-8588, Japan
   \and Department of Electrical Engineering, National Institute of Technology, Tokyo College, 1220-2 Kunugida-machi, Hachioji, Tokyo 193-0997, Japan
   \and Division of Fundamental Mathematical Science, RIKEN Center for Interdisciplinary Theoretical and Mathematical Sciences (iTHEMS), 2-1 Hirosawa, Wako, Saitama 351-0198, Japan
   \and Planetary Exploration Research Center, Chiba Institute of Technology, Chiba 275-0016, Japan
   \and Astronomical Institute, Graduate School of Science, Tohoku University, 6-3 Aramaki, Aoba-ku, Sendai 980-8578, Japan}

  \abstract
{Dust coagulation is the first step toward planet formation.
Dust aggregates are expected to become highly porous during the initial hit-and-stick growth phase.
However, the collisional pathway from fluffy to moderately compact aggregates remains unclear.}
   {We investigate whether collisional compression can produce moderately compact dust aggregates by introducing an energetic framework based on compaction work.}
   {We define the compaction work as the work required to compress an aggregate from one filling factor to another against its compressive strength. This work is dissipated rather than stored. We parameterized the effective compression energy as \(K_{\rm comp}=\epsilon_{\rm comp}E_{\rm imp}\), where \(E_{\rm imp}\) is the impact energy and \(\epsilon_{\rm comp}\) is the fraction of this energy that effectively contributes to bulk compaction.
We applied this framework to repeated bouncing, sticking growth, and the growth--fragmentation equilibrium and estimated the number of collisions available in a protoplanetary disk.}
{Repeated bouncing can rapidly compact aggregates if it occurs. However, it is an optimistic limiting case because very fluffy aggregates are unlikely to rebound. Moreover, the effective compaction efficiency is bounded above by the fraction of the impact energy dissipated in each aggregate and is likely smaller than this bound.
During sticking growth, our comparison with a model based on dust \(N\)-body simulations indicates very inefficient bulk compaction, with \(\epsilon_{\rm comp}\lesssim10^{-3}\) for the collision history considered here.
Thus, once aggregates become extremely fluffy, energetic sticking collisions alone cannot easily restore moderate filling factors.
In contrast, an idealized merge--compress--fragment cycle suggests that reaching \(\phi\sim0.1\) requires relatively high effective compaction efficiency, \(\epsilon_{\rm comp}\sim0.1\)--1 in our simplified model.
The number of collisions in pressure bumps or rings can be large enough for repeated processing, particularly in the inner disk.}
   {The main bottleneck for collisional compaction is not necessarily the number of collisions but the efficiency with which impact energy is converted into bulk compaction.
Future microphysical simulations should measure the filling factor of the largest remnant in repeated fragmenting collisions to determine whether the required high effective compaction efficiencies are actually realized.}


\maketitle
\nolinenumbers

\section{Introduction}
\label{sec:introduction}

Dust coagulation is the first step toward planet formation in protoplanetary disks \citep[e.g.,][]{Weidenschilling77,Hayashi81, Testi14,Birnstiel24}.
The collisional evolution of dust aggregates determines their mass, size, and porosity and therefore affects radial drift, fragmentation, and planetesimal formation.
Because dust aggregates are porous assemblies of submicron monomers, their collisional outcomes depend on microphysical processes.

The microphysics of aggregate collisions has been studied through laboratory experiments and dust \(N\)-body simulations.
Experiments have revealed sticking, bouncing, compaction, and fragmentation of porous aggregates \citep[e.g.,][]{BlumWurm00,BlumMuench93,Langkowski08,Weidling09,Guttler10,Kothe13,Brisset17,Blum18,MusiolikWurm19}.
Numerical simulations have clarified how these outcomes depend on monomer contact mechanics, aggregate structure, impact parameters, mass ratios, and collision energy \citep[e.g.,][]{DominikTielens97,Wada07,Wada08,Wada09,Suyama08,Suyama12,Wada11,PaszunDominik09,Seizinger12,SeizingerKley13,Hasegawa21, Hasegawa23, Tanaka23, Oshiro25}.
These studies show that porosity and coordination number are key quantities controlling whether aggregates stick, bounce, compact, or fragment.

A major challenge is that aggregates can become extremely fluffy during the initial hit-and-stick growth phase.
Porous growth models predict that dust aggregates may reach very low volume filling factors before they are significantly compacted \citep[e.g.,][]{Mukai92, Ossenkopf93, Ormel07,Okuzumi09,Okuzumi12,Kataoka13a,Kataoka13b,GarciaGonzalez20}.
Disk-scale dust-evolution models that include bouncing, fragmentation, erosion, or porosity evolution also show that collisional outcomes can strongly limit the path from fluffy aggregates to larger pebbles \citep[e.g.,][]{Zsom10,Krijt15,Michoulier24, DominikDullemond24}.
Once such fluffy structures are formed, it is unclear how efficiently subsequent collisions can raise the filling factor.
Sticking collisions create new voids as well as compress existing structures, and bouncing itself appears to require already compact aggregates with high coordination numbers \citep{Wada11,SeizingerKley13,Oshiro25}.
Thus, the microphysical origin of partial compaction remains uncertain.

This problem is now directly relevant to observations.
Millimeter and submillimeter polarization observations with the Atacama Large Millimeter/submillimeter Array (ALMA) provide constraints on dust aggregate properties because polarization depends on grain size, porosity, composition, and scattering or alignment mechanisms \citep[e.g.,][]{Kataoka15,Kataoka16a,Yang16a,Tazaki17,Stephens17,Hull18,Harrison24}.
The optical properties of aggregate grains are also sensitive to porosity and internal structure, which affects the interpretation of continuum and polarization observations \citep[e.g.,][]{Min16,Liu24}.
Recent modeling of disk continuum and polarization observations suggests that some disks may contain moderately porous aggregates, with filling factors of \(\phi\sim0.1\), rather than either compact grains or extremely fluffy aggregates \citep[e.g.,][]{Tazaki19,Zhang23,Ueda24}.
If this interpretation is correct, initially fluffy aggregates must be partially compacted during disk evolution.

In this paper, we introduce compaction work as a simple framework for quantifying collisional compaction.
Compaction work is the work required to compress an aggregate from one filling factor to another against its compressive strength. It is dissipated at monomer contacts rather than stored in the aggregate.
We parameterized the part of the impact energy that effectively contributes to bulk compaction by an effective compaction efficiency, \(\epsilon_{\rm comp}\).
This parameter is not a microscopic material constant but a measure of how efficiently a given collision history increases the filling factor.

The structure of this paper is as follows.
In Sect.~\ref{sec:energy}, we introduce the compaction work of a dust aggregate and define the effective compaction efficiency, \(\epsilon_{\rm comp}\).
In Sect.~\ref{sec:applications}, we apply this framework to three idealized collisional pathways: repeated bouncing, sticking growth, and growth--fragmentation equilibrium.
In Sect.~\ref{sec:discussion}, we estimate the number of collisions expected in trapped disk regions and compare our results with previous microphysical collision simulations, laboratory experiments, disk-evolution models, and disk observations.
Our goal is to identify which collisional pathways can plausibly allow initially fluffy aggregates to reach \(\phi\sim0.1\), and which microphysical quantities must be measured in future simulations.

\section{Compaction work}
\label{sec:energy}

We define compaction work as the work required to compress a dust aggregate from one filling factor to another.
We use this quantity to evaluate how much of the impact energy must contribute to bulk compaction during collisions.

Let us consider a dust aggregate with a mass \(m\), volume \(V\), and filling factor \(\phi\), compressed by external energy, such as that supplied by collisions.
We define compaction work (\(W_{\rm comp}\)) as the work required to compress an aggregate from \(\phi_s\) to \(\phi_e\), or equivalently from volume \(V_s\) to \(V_e\), against the compressive strength \(P_{\rm comp}(\phi)\):
\begin{equation}
W_{\rm comp}(\phi_s\rightarrow\phi_e)=-\int_{V_s}^{V_e} P_{\rm comp}(\phi)\,dV.
\label{eq:mechanicalwork}
\end{equation}
Here, \(V_s\) and \(V_e\) are the aggregate volumes corresponding to \(\phi_s\) and \(\phi_e\), respectively.
We adopt the compressive strength model motivated by \citet{Kataoka13a} and \citet{Tatsuuma23}.
For an aggregate with volume filling factor $\phi$, the compressive strength is written as
\begin{equation}
P_{\rm comp}(\phi)
=
\frac{E_{\rm roll}}{r_0^3}
\left(
\frac{1}{\phi}
-
\frac{1}{\phi_{\rm max}}
\right)^{-3}.
\label{eq:compressivestrength}
\end{equation}
Here, $E_{\rm roll}$ is the rolling energy of a monomer contact, $r_0$ is the monomer radius, and $\phi_{\rm max}$ is the maximum volume filling factor. Following \citet{Tatsuuma23}, we take
\begin{equation}
\phi_{\rm max}=\frac{\sqrt{2}\pi}{6}\simeq0.74,
\label{eq:phimax}
\end{equation}
the closest-packing value of the face-centered cubic structure, with which Eq.~(\ref{eq:compressivestrength}) reproduces their compression simulations.
However, \citet{Tatsuuma23} considered static compression, whereas collisional compression is dynamic.
The maximum filling factor that can actually be reached may depend on the mode of compression and may be smaller than \(\phi_{\rm max}\) (for example, random close packing of monodisperse spheres gives \(\phi\simeq0.64\)).
We therefore indicate the range \(\phi>0.4\) by gray bands in the figures below.
For the numerical examples in this paper, we adopt the fiducial icy monomer parameters of \citet{Kataoka13a,Tatsuuma23}: \(r_0=0.1\,\mu{\rm m}\), \(\rho_0=1.0\,{\rm g\,cm^{-3}}\), surface energy \(\gamma=100\,{\rm mJ\,m^{-2}}\), and critical rolling displacement \(\xi_{\rm crit}=8\)\,\AA.
The corresponding rolling energy is \(E_{\rm roll}=6\pi^2\gamma r_0\xi_{\rm crit}=4.74\times10^{-9}\,{\rm erg}\).
We note that this compressive-strength prescription is closely related to that adopted by \citet{Tanaka23} in their compression model for sequential collisions with high mass ratios.

We now evaluate Eq.~(\ref{eq:mechanicalwork}) by substituting the compressive strength given by Eq.~(\ref{eq:compressivestrength}).
For an aggregate with a fixed mass \(m\), the volume is related to the filling factor by $m=\rho_0 \phi V$.
Therefore,
\begin{equation}
dV
=
-
\frac{m}{\rho_0\phi^2}
d\phi .
\end{equation}
The compaction work required to compress the aggregate from \(\phi_s\) to \(\phi_e\) is then
\begin{equation}
W_{\rm comp}
\left(\phi_s\rightarrow\phi_e
\right)
=
\frac{m}{\rho_0}
\int_{\phi_s}^{\phi_e}
P_{\rm comp}(\phi)
\frac{d\phi}{\phi^2}.
\end{equation}
Substituting Eq.~(\ref{eq:compressivestrength}), we obtain
\begin{equation}
W_{\rm comp}
\left(\phi_s\rightarrow\phi_e
\right)
=
\frac{mE_{\rm roll}}{2\rho_0 r_0^3}
\left[
\left(
\frac{1}{\phi_e}
-
\frac{1}{\phi_{\rm max}}
\right)^{-2}
-
\left(
\frac{1}{\phi_s}
-
\frac{1}{\phi_{\rm max}}
\right)^{-2}
\right].
\end{equation}
This equation gives the energy required to compress the dust aggregate from the initial filling factor \(\phi_s\) to the final filling factor \(\phi_e\).

We emphasize that \(P_{\rm comp}(\phi)\) is a plastic yield stress rather than a conservative restoring stress. The compaction work is thus dissipated irreversibly at monomer contacts and is not stored in the aggregate, so an aggregate that later de-compacts does not release energy.

Now, we apply this concept to collisional compression.
We first consider the total impact energy \(E_{\rm imp}\), whose partition depends on the collision geometry and outcome.
Throughout this paper, \(E_{\rm imp}\) denotes the kinetic energy in the center-of-mass frame, \(E_{\rm imp}=\mu v^2/2\), where \(v\) is the relative velocity and \(\mu\) is the reduced mass (\(\mu=m/2\) for an equal-mass pair and \(\mu=m\) for a collision with a rigid wall).
In an equal-mass head-on collision, the energy available for deformation may be shared by the two aggregates, whereas in a collision with a rigid wall it is mainly deposited in the dust aggregate.
Offset collisions can convert part of the impact energy into translation and rotation, and fragmenting collisions can leave part of it as kinetic energy of fragments.
The energy deposited inside an aggregate can excite internal monomer motions and elastic vibrations, and it can be dissipated through rolling, sliding, twisting, and normal displacements at monomer contacts~\citep[e.g.,][]{DominikTielens97,Krijt13,Krijt14}.
Only the part that contributes to bulk compaction is counted as the effective compression energy.
We denote this effective compression energy by \(K_{\rm comp}\) and parameterize it as
\begin{equation}
K_{\rm comp}
=
\epsilon_{\rm comp}E_{\rm imp}.
\end{equation}
A similar energy-budget idea was adopted by \citet{Tanaka23} in their high-mass-ratio compression model (see Sect.~\ref{subsec:tanaka_connection}).

We then determine the final filling factor by equating this effective compression energy to the compaction work required to reduce the aggregate volume,
\begin{equation}
W_{\rm comp}
\left(
\phi_s\rightarrow\phi_e
\right)
=
K_{\rm comp}.
\end{equation}
This becomes
\begin{equation}
\phi_e
=
\left\{
\left[
\frac{2\rho_0 r_0^3}{mE_{\rm roll}}
\epsilon_{\rm comp}E_{\rm imp}
+
\left(
\frac{1}{\phi_s}
-
\frac{1}{\phi_{\rm max}}
\right)^{-2}
\right]^{-1/2}
+
\frac{1}{\phi_{\rm max}}
\right\}^{-1}.
\label{eq:phie}
\end{equation}
This expression gives the final filling factor \(\phi_e\) of a compressed aggregate as a function of the initial filling factor \(\phi_s\), the impact energy \(E_{\rm imp}\), the effective compaction efficiency \(\epsilon_{\rm comp}\), and the material parameters that determine the compressive strength.
The impact energy affects the final filling factor only through the effective compression energy \(K_{\rm comp}=\epsilon_{\rm comp}E_{\rm imp}\).
Therefore, collisions with the same \(E_{\rm imp}\) can produce different degrees of compaction depending on how efficiently the impact energy contributes to bulk compaction.
In the following section, we apply this framework to several idealized collisional pathways.

\section{Applications to idealized collisional pathways}
\label{sec:applications}

In this section, we apply the framework introduced in Sect.~\ref{sec:energy} to three idealized collisional pathways in protoplanetary disks: repeated bouncing compaction, sticking growth, and growth--fragmentation equilibrium.
In each case, we examine how the filling factor evolves for different values of the effective compaction efficiency, \(\epsilon_{\rm comp}\).

\subsection{Repeated bouncing compaction}
\label{subsec:repeated_bouncing_compaction}

We first consider repeated bouncing collisions.
Assume a dust aggregate with an initial filling factor \(\phi_{\rm ini}\), and suppose that identical aggregates repeatedly collide with a fixed collision velocity $v_{\rm coll}$ and rebound without mass growth.
In this case, the mass of each aggregate remains fixed, and the compressive state can be updated after each bouncing event using Eq.~(\ref{eq:phie}).

For an equal-mass collision between two aggregates of mass \(m\), the total impact energy is
\begin{equation}
E_{\rm imp}
=
\frac{1}{2}\mu v_{\rm coll}^2
=
\frac{1}{4}m v_{\rm coll}^2,
\end{equation}
where \(\mu=m/2\) is the reduced mass.
We define \(\epsilon_{\rm comp}\) as the fraction of this total impact energy that effectively contributes to the bulk compaction of one of the aggregates.
For example, if the impact energy is equally partitioned between the two identical aggregates and all of the deposited energy contributes to bulk compaction, then \(\epsilon_{\rm comp}=0.5\).
Smaller values of \(\epsilon_{\rm comp}\) correspond to additional losses into rebound motion, rotation, internal vibrations, or other dissipative channels.

The recurrence relation for repeated bouncing is then
\begin{equation}
\phi_{n+1}
=
\left\{
\left[
\frac{\epsilon_{\rm comp}\rho_0r_0^3}{2E_{\rm roll}}
v_{\rm coll}^2
+
\left(
\frac{1}{\phi_n}
-
\frac{1}{\phi_{\rm max}}
\right)^{-2}
\right]^{-1/2}
+
\frac{1}{\phi_{\rm max}}
\right\}^{-1}.
\label{eq:repeated_bouncing}
\end{equation}
Here, we assume that the effective compaction efficiency is constant over the repeated bouncing events.
This recurrence relation should be regarded as an idealized model for repeated bouncing compaction.
It is useful to note that Eq.~(\ref{eq:repeated_bouncing}) has a simple analytic form:
\begin{equation}
\phi_n
=
\left[
\left\{
n
\frac{\epsilon_{\rm comp}\rho_0 r_0^3}{2E_{\rm roll}}
v_{\rm coll}^2
+
\left(
\frac{1}{\phi_0}
-
\frac{1}{\phi_{\rm max}}
\right)^{-2}
\right\}^{-1/2}
+
\frac{1}{\phi_{\rm max}}
\right]^{-1}.
\label{eq:repeated_bouncing_analytic}
\end{equation}

\begin{figure}[ht!]
\centering
\includegraphics[width=\hsize]{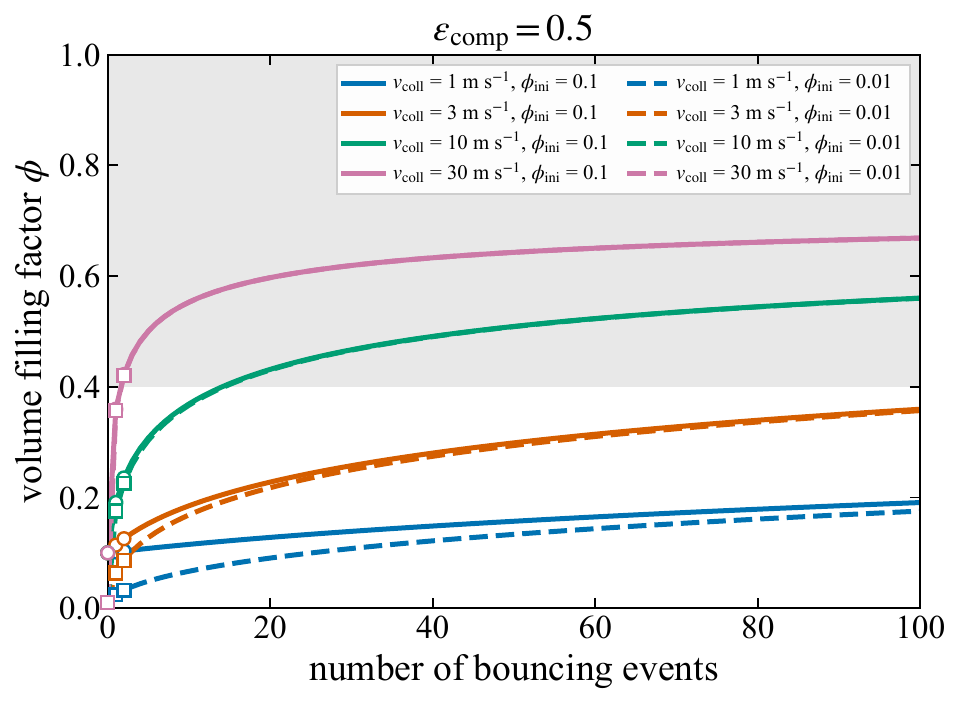}
\caption{
Evolution of the volume filling factor during repeated bouncing events for different collision velocities and initial filling factors.
The effective compaction efficiency is set to \(\epsilon_{\rm comp}=0.5\), corresponding to the optimistic equal-partition limit for symmetric equal-mass collisions.
The solid and dashed curves correspond to \(\phi_{\rm ini}=0.1\) and 0.01, respectively.
The open circles (\(\phi_{\rm ini}=0.1\)) and squares (\(\phi_{\rm ini}=0.01\)) mark the first three bouncing events.
The gray band (\(\phi>0.4\)) marks the range in which the maximum attainable filling factor may depend on the mode of compression (Sect.~\ref{sec:energy}).
Higher collision velocities lead to more efficient compaction because the effective compression energy scales as \(v_{\rm coll}^2\).
The convergence between different initial filling factors indicates that repeated bouncing rapidly erases the memory of the initial aggregate structure.
}
\label{fig:bounce_different_vcoll}
\end{figure}

Figure~\ref{fig:bounce_different_vcoll} shows the evolution of the filling factor for different collision velocities and initial filling factors.
Here, we set \(\phi_{\rm ini}=0.1\) and \(0.01\), and adopt \(\epsilon_{\rm comp}=0.5\), corresponding to the optimistic equal-partition limit for symmetric equal-mass bouncing collisions.
The filling factor increases rapidly during the first few bouncing events because the compaction work required at low filling factors is small compared with the effective compression energy supplied by the first collision.
The results for different \(\phi_{\rm ini}\) quickly approach each other, indicating that repeated bouncing rapidly erases the memory of the initial filling factor.
The final filling factor is higher for larger \(v_{\rm coll}\), as expected from \(K_{\rm comp}\propto v_{\rm coll}^2\).

\begin{figure}[ht!]
\centering
\includegraphics[width=\hsize]{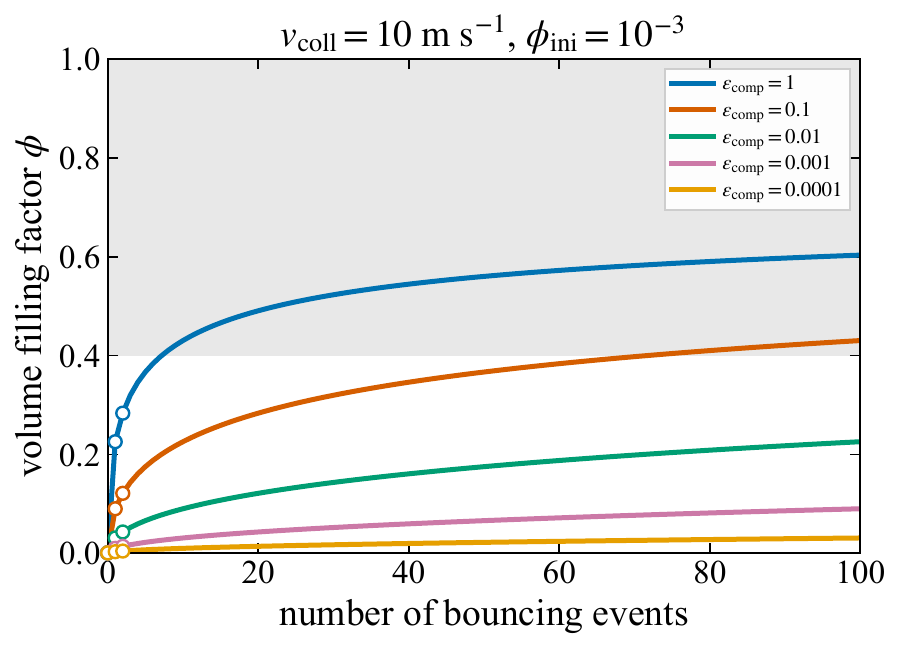}
\caption{
Evolution of the volume filling factor during repeated bouncing events for different compaction efficiencies.
The initial filling factor is \(\phi_{\rm ini}=10^{-3}\), and the collision velocity is fixed at \(v_{\rm coll}=10\,{\rm m\,s^{-1}}\).
The open circles mark the first three bouncing events.
Evolution is controlled by the effective compression energy \(K_{\rm comp}\), which is proportional to \(\epsilon_{\rm comp}v_{\rm coll}^{2}\).
For small \(\epsilon_{\rm comp}\), the filling factor has not yet converged within the first 100 bouncing events.
The gray band is the same as in Fig.~\ref{fig:bounce_different_vcoll}.
}
\label{fig:bounce_different_eps}
\end{figure}

Figure~\ref{fig:bounce_different_eps} shows the dependence on the effective compaction efficiency \(\epsilon_{\rm comp}\).
We include \(\epsilon_{\rm comp}=1\) as a formal upper limit, in which the entire center-of-mass kinetic energy is used to compact one aggregate.
In the symmetric equal-partition limit for two identical aggregates, the maximum effective value for one aggregate is \(\epsilon_{\rm comp}=0.5\).
A head-on impact onto a rigid wall at the same \(v_{\rm coll}\), with all of the impact energy deposited into the aggregate, would correspond to \(\epsilon_{\rm comp}=2\) in the present parameterization.
Because Eq.~(\ref{eq:repeated_bouncing}) depends on \(\epsilon_{\rm comp}\) and \(v_{\rm coll}\) only through \(\epsilon_{\rm comp}v_{\rm coll}^2\), this case is identical to the \(\epsilon_{\rm comp}=1\) curve with \(v_{\rm coll}\) replaced by \(\sqrt{2}\,v_{\rm coll}\).
The filling factor after 100 bouncing events remains sensitive to \(\epsilon_{\rm comp}\), demonstrating that \(\epsilon_{\rm comp}\) controls how rapidly repeated bouncing can compact aggregates.

\begin{figure}[ht!]
\centering
\includegraphics[width=\hsize]{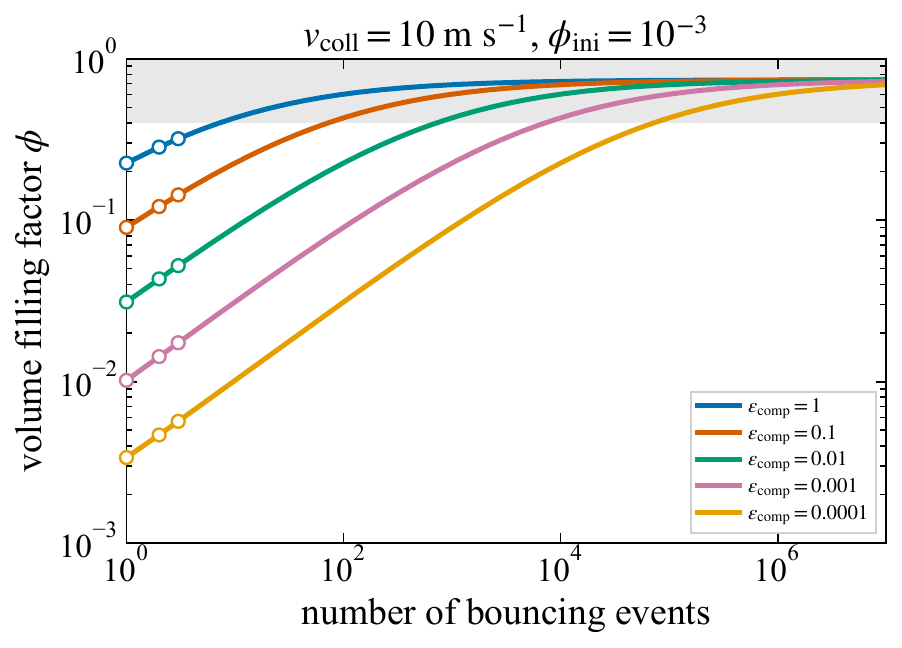}
\caption{
Long-term evolution of the volume filling factor in the repeated-bouncing model.
The initial filling factor is \(\phi_{\rm ini}=10^{-3}\), and the collision velocity is fixed at \(v_{\rm coll}=10\,{\rm m\,s^{-1}}\).
The open circles mark the first three bouncing events.
The calculation is extended to \(10^7\) bouncing events, motivated by the large collision counts possible in trapped disk regions.
For small \(\epsilon_{\rm comp}\), the approach to the asymptotic compaction level requires \(10^6\)--\(10^7\) bouncing events.
The gray band is the same as in Fig.~\ref{fig:bounce_different_vcoll}.}
\label{fig:repeated_bouncing_long_term}
\end{figure}

Figure~\ref{fig:repeated_bouncing_long_term} extends the repeated-bouncing calculation to \(10^7\) events.
This range is motivated by the collision-count estimate in Sect.~\ref{subsec:collision_count}: in the fiducial trapped-disk model, compact \(1~{\rm mm}\) aggregates experience \(\sim10^6\) collisions over \(10^6~{\rm yr}\) at \(1~{\rm au}\), while the number decreases to \(\sim10^5\), \(\sim10^4\), and \(\sim10^3\) at \(3\), \(10\), and \(30~{\rm au}\), respectively.
In the formal limit of infinitely many bouncing events, the filling factor approaches \(\phi_{\rm max}\), although the maximum filling factor attainable by dynamic compression may be smaller (Sect.~\ref{sec:energy}). For this reason, we shade the range \(\phi>0.4\). Reaching this limit would generally require more collisions than are available outside the innermost disk, especially for small \(\epsilon_{\rm comp}\).
Nevertheless, even inefficient compaction may become significant over \(10^6\)--\(10^7\) bouncing events if aggregates remain trapped for long times.

The calculations in this subsection show that repeated bouncing can, in principle, compact aggregates rapidly, even when the initial filling factor is extremely low.
This rapid early compaction occurs because the compressive strength is very small at low filling factors; for \(\phi \ll \phi_{\rm max}\), Eq.~(\ref{eq:compressivestrength}) gives \(P_{\rm comp}\propto\phi^3\).
Therefore, only a small amount of compression energy is required to increase \(\phi\) from an initially fluffy state.
At the same time, the number of bouncing events required to approach the long-term compaction level depends strongly on \(\epsilon_{\rm comp}\).
Repeated bouncing should therefore be interpreted as an optimistic limiting case: very fluffy aggregates may not bounce in the first place, and much of the impact energy may be converted into rebound motion, rotation, internal vibrations, and other dissipative channels rather than bulk compaction.
We return to these issues in Sect.~\ref{dis:bouncing_condition}.

\subsection{Compaction in sticking collisions}
\label{subsec:sticking_collisions}

We next consider collisions in the hit-and-stick regime.
When the collision velocity is sufficiently low, two colliding aggregates stick to each other rather than rebound or fragment.
In this case, sticking does not necessarily imply compaction.
Instead, a new void is created between the two aggregates at the moment of sticking, and the volume filling factor can decrease.

We first summarize the analytic volume-evolution prescription based on dust \(N\)-body simulations, which we refer to as the Suyama model \citep{Suyama12}.
We then compare this prescription with the energy-budget model introduced in Sect.~\ref{sec:energy}, and use the comparison to estimate the effective compaction efficiency during sticking growth.
\subsubsection{Suyama model}
\label{subsec:suyama_model}

We describe the volume evolution in sticking collisions using the analytic recipe of \citet{Suyama12}, following the form used by \citet{Okuzumi12}.
Hereafter, we refer to this prescription as the Suyama model.
\citet{Okuzumi12} used this recipe to compute the porosity evolution of aggregates, including collisional compression, in a protoplanetary disk, and showed that collisional compression alone does not prevent the formation of highly porous aggregates.
The Suyama-model calculation below is an idealized equal-mass, constant-velocity version of their calculation. Our aim is to reinterpret it in terms of an effective compaction efficiency.
Let $V_1$ and $V_2$ be the volumes of the two colliding aggregates, and let $V_{1+2}$ be the volume of the merged aggregate after possible collisional compression.
The impact energy is
\begin{equation}
E_{\rm imp}
=
\frac{m_1m_2}{2(m_1+m_2)}
\Delta v^2 ,
\end{equation}
where \(\Delta v\) is the relative collision velocity.
In the hit-and-stick limit, the volume of the merged aggregate before collisional compression is
\begin{equation}
V_{1+2,{\rm HS}}
=
V_1+V_2+V_{\rm void},
\end{equation}
where
\begin{equation}
V_{\rm void}
=
\min
\left[
0.99
-
1.03
\ln
\left(
\frac{2}{V_1/V_2+1}
\right),
6.94
\right]
V_2 ,
\end{equation}
with $V_2\leq V_1$.
For equal-size collisions, $V_1\simeq V_2$, and the newly created void is comparable to the initial aggregate volume.

For finite impact energies, we adopt the fitting formula of \citet{Suyama12} for the final volume.
For the case
$V_{1+2,{\rm HS}}^{5/6}>V_1^{5/6}+V_2^{5/6}$,
the final volume is written as
\begin{equation}
V_{1+2}
=
\begin{cases}
V_{\rm p},
&
E_{\rm imp}<3bE_{\rm roll},
\\
V_{\rm c},
&
E_{\rm imp}>3bE_{\rm roll},
\end{cases}
\end{equation}
where
\begin{align}
V_{\rm p}
&=
\left[
\left(
1-\dfrac{E_{\rm imp}}{3bE_{\rm roll}}
\right)
V_{1+2,{\rm HS}}^{5/6}
+
\dfrac{E_{\rm imp}}{3bE_{\rm roll}}
\left(
V_1^{5/6}+V_2^{5/6}
\right)
\right]^{6/5},
\\
V_{\rm c}
&=
\left[
\dfrac{(3/5)^5(E_{\rm imp}-3bE_{\rm roll})}
{N_{1+2}^5 b E_{\rm roll} V_0^{10/3}}
+
\left(
V_1^{5/6}+V_2^{5/6}
\right)^{-4}
\right]^{-3/10}.
\end{align}

For the case
$V_{1+2,{\rm HS}}^{5/6}<V_1^{5/6}+V_2^{5/6}$,
we use
\begin{equation}
V_{1+2}
=
\left[
\dfrac{(3/5)^5E_{\rm imp}}
{N_{1+2}^5 b E_{\rm roll} V_0^{10/3}}
+
V_{1+2,{\rm HS}}^{-10/3}
\right]^{-3/10}.
\end{equation}
Here, \(N_{1+2}\) is the total number of monomers in the merged aggregate, \(V_0\) is the monomer volume, and \(b\) is the numerical factor introduced in the Suyama model. We adopt \(b=0.15\).

The first branch corresponds to partial compression of the newly created void.
The second branch applies when the newly created void is completely crushed and the remaining impact energy further compresses the merged aggregate.
The third branch is used when the hit-and-stick volume does not contain an additional positive fractal void in the sense of the Suyama model.

This prescription shows that sticking collisions are not equivalent to direct compaction.
At low impact energies, the collision mainly produces a new void and the filling factor decreases.
Even when \(E_{\rm imp}\) exceeds \(3bE_{\rm roll}\), a part of the impact energy is first used to crush the newly created void before further compression of the merged aggregate occurs.
Therefore, the effective compaction efficiency in sticking collisions is expected to be much smaller than the idealized bouncing case considered in the previous subsection.

\subsubsection{Energy-budget toy model}
\label{subsec:energy_budget_toy_model}

We now compare the Suyama model with a simplified energy-budget toy model.
In this model, we separate void creation by hit-and-stick growth from subsequent collisional compression.
We consider a collision between two identical dust aggregates that first stick and form a hit-and-stick aggregate.
At the moment of hit-and-stick contact, the merged aggregate is assumed to have the hit-and-stick volume
\begin{equation}
V_{\rm HS}
=
V_1+V_2+V_{\rm void}.
\end{equation}
The corresponding filling factor is
\begin{equation}
\phi_{\rm HS}
=
\frac{M}{\rho_0 V_{\rm HS}},
\end{equation}
where \(M=2m\) is the mass of the merged aggregate.
We then regard this hit-and-stick state as the initial state for subsequent compression, and apply Eq.~(\ref{eq:phie}) by setting \(\phi_s=\phi_{\rm HS}\).
This gives the final filling factor \(\phi_e\) of the merged aggregate after collisional compression.
Because \(W_{\rm comp}\) is dissipated rather than stored, the decrease in the filling factor in the hit-and-stick step does not release any energy; it only resets the state from which the subsequent compaction is measured.

Motivated by the compression threshold in the Suyama model, we assume that only the impact energy above \(3bE_{\rm roll}\) can contribute to bulk compaction.
We then parameterize the effective compression energy as
\begin{equation}
K_{\rm comp}
=
\epsilon_{\rm comp}
\max
\left(
E_{\rm imp}-3bE_{\rm roll},0
\right).
\end{equation}
We then determine the post-collision filling factor \(\phi_{\rm new}\) by
equating the effective compression energy to the compaction
work required to compress the aggregate from the hit-and-stick
state to the final state:
\begin{equation}
W_{\rm comp}
\left(
\phi_{\rm HS}\rightarrow\phi_{\rm new}
\right)
=
K_{\rm comp}.
\end{equation}

\begin{figure}[ht!]
\centering
\includegraphics[width=\hsize]{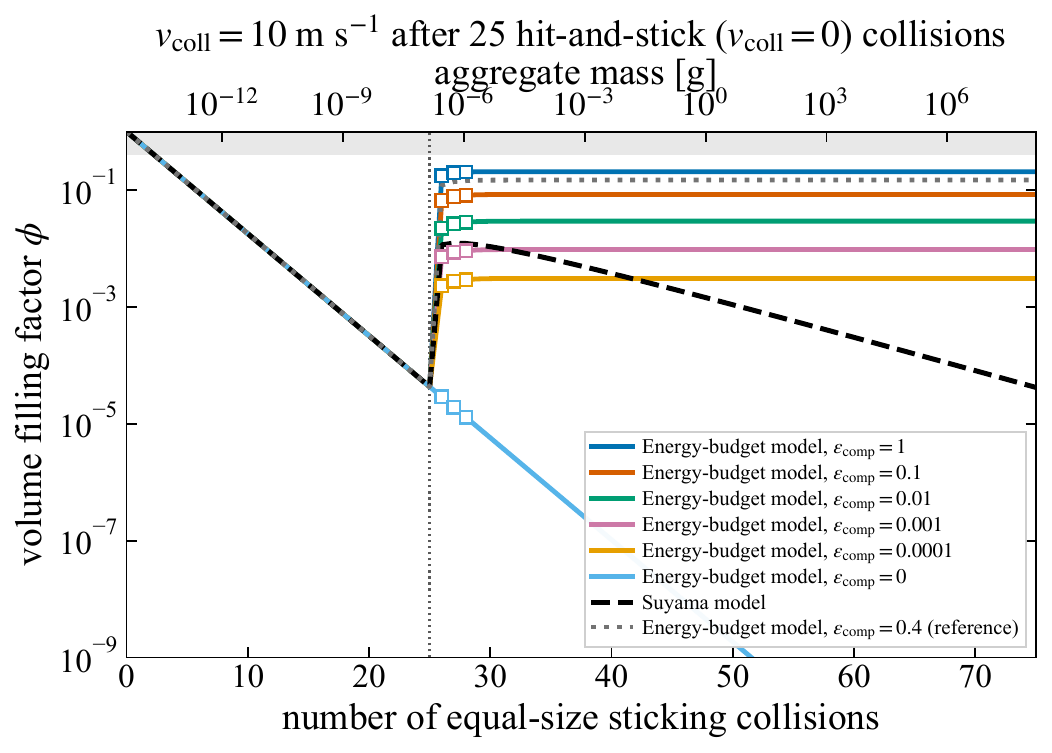}
\caption{
Evolution of the volume filling factor in a sequence of equal-size sticking collisions.
The calculation begins from a single monomer (\(m_0=4.2\times10^{-15}\)~g, \(\phi_0=1\)). The upper axis shows the aggregate mass.
For the first 25 collisions, we assume the hit-and-stick limit, \(v_{\rm coll}=0\).
After that, the collision velocity is switched to \(v_{\rm coll}=10~{\rm m~s^{-1}}\), as marked by the vertical dotted line.
The solid curves show the energy-budget model, in which the aggregate first obtains the hit-and-stick volume \(V_{\rm HS}\) and a fraction \(\epsilon_{\rm comp}\) of the excess impact energy, \(E_{\rm imp}-3bE_{\rm roll}\), is subsequently used to compress the aggregate.
The dashed black curve shows the Suyama model.
The dotted gray curve represents the energy-budget model with \(\epsilon_{\rm comp}=0.4\), shown only as a reference value (see Sect.~\ref{subsec:tanaka_connection}).
The open symbols mark the first three collisions after the velocity is switched to \(v_{\rm coll}=10~{\rm m~s^{-1}}\).
The gray band is the same as in Fig.~\ref{fig:bounce_different_vcoll}.
}\label{fig:sticking_two_stage}
\end{figure}

Figure~\ref{fig:sticking_two_stage} shows the resulting filling factor evolution.
To mimic the filling factor evolution in a protoplanetary disk, we adopt a two-stage collision history.
During the first 25 equal-size sticking collisions, we take the hit-and-stick limit, \(v_{\rm coll}=0\).
After this initial fractal-growth phase, we suddenly switch to \(v_{\rm coll}=10~{\rm m~s^{-1}}\).
In a real disk, the collision velocity would increase more gradually as aggregates grow and decouple from the gas \citep{Okuzumi12}, but this discontinuous switch is useful for testing how much compaction would occur if an initially fractal aggregate were exposed to energetic collisions.

The solid curves show the energy-budget model for different values of \(\epsilon_{\rm comp}\), while the dashed black curve shows the Suyama model with the same collision-velocity history.
For larger \(\epsilon_{\rm comp}\), the aggregate is compressed after the velocity switch and reaches a higher filling factor.
The Suyama model remains below the \(\epsilon_{\rm comp}=10^{-3}\) energy-budget curve at late times, suggesting that the effective compaction efficiency in the Suyama prescription is at most of order \(10^{-3}\) for this collision history.
Thus, even after an initially fractal aggregate experiences energetic collisions, only a very small fraction of the available impact energy appears to contribute to bulk compaction.

The toy-model curves approach nearly constant filling factors at large collision numbers.
This behavior is a natural consequence of the assumptions of equal-size and constant-velocity collisions.
For equal-size hit-and-stick collisions, \(V_1=V_2\), and therefore
\begin{equation}
V_{\rm HS}
=
2.99V_1 .
\end{equation}
Thus, the hit-and-stick step reduces the filling factor by a fixed factor,
\begin{equation}
\phi_{\rm HS}
=
\frac{2}{2.99}\phi
\simeq
0.67\phi .
\end{equation}

For equal-size collisions with a constant collision velocity, the impact energy per unit mass is independent of aggregate mass.
Let \(m_0=(4\pi/3)\rho_0 r_0^3\) be the monomer mass.
The energy-budget model consequently approaches a fixed point where void creation by hit-and-stick growth balances collisional compression.
At the fixed point, the filling factor satisfies
\begin{equation}
X(\phi_{\rm eq})-X(f_{\rm HS}\phi_{\rm eq})
\simeq
\frac{3\epsilon_{\rm comp}}{2\pi}
\frac{m_0v_{\rm coll}^2}{8E_{\rm roll}},
\label{eq:sticking_fixed_point}
\end{equation}
where
\begin{equation}
X(\phi)\equiv
\left(
\frac{1}{\phi}
-
\frac{1}{\phi_{\rm max}}
\right)^{-2},
\qquad
f_{\rm HS}\equiv \frac{2}{2.99}.
\label{eq:X_fHS}
\end{equation}
Here, we neglect the threshold term per monomer in the large-\(N\) limit.
For \(\phi_{\rm eq}\ll\phi_{\rm max}\), Eq.~(\ref{eq:sticking_fixed_point}) becomes
\begin{equation}
\phi_{\rm eq}
\simeq
\left[
\frac{3}{2\pi(1-f_{\rm HS}^2)}
\frac{m_0v_{\rm coll}^2}{8E_{\rm roll}}
\epsilon_{\rm comp}
\right]^{1/2}.
\label{eq:sticking_fixed_point_asymptotic}
\end{equation}

The plateau in Fig.~\ref{fig:sticking_two_stage} is therefore a direct consequence of assuming constant \(v_{\rm coll}\), constant \(\epsilon_{\rm comp}\), and equal-size sticking collisions.
The continued decrease in the Suyama model indicates even less efficient conversion of impact energy into bulk compaction than in this fixed-efficiency toy model.

We emphasize that the inferred \(\epsilon_{\rm comp}\) is not a universal microscopic efficiency.
It is an effective parameter defined within the present energy-budget model, and its numerical value depends on the assumed collision history, the equal-size collision geometry, and the adopted definition of the excess energy above \(3bE_{\rm roll}\).
Nevertheless, the comparison is useful because it shows that the Suyama model corresponds to extremely inefficient bulk compaction.

\subsubsection{Connection to high-mass-ratio compression}
\label{subsec:tanaka_connection}
The effective compaction efficiency introduced in the present toy model also provides a useful connection to the high-mass-ratio compression model of \citet{Tanaka23}.
They show, using \(N\)-body simulations, that sequential impacts of many small aggregates formed by ballistic cluster--cluster aggregation (BCCA) onto a larger target can compress aggregates much more efficiently than equal-mass collisions.
In their model, the parameter \(B\) represents the fraction of the remaining impact energy that is used for compression work after the preceding void-crushing or compression threshold has been exceeded. They adopted \(B=0.4\) to reproduce their numerical results.

This relatively large value should not be mapped one-to-one onto \(\epsilon_{\rm comp}=0.4\).
In high-mass-ratio collisions, the impact energy is essentially that carried by the small impactor, and the compression is localized around the impactor part.
This differs from equal-mass sticking collisions, where a large new void is created and the impact energy is distributed over the whole merged aggregate.
Thus, the Tanaka model should be interpreted as representing a much more efficient compaction regime than the equal-mass Suyama evolution, rather than as a direct calibration of \(\epsilon_{\rm comp}\).

\subsection{Growth--fragmentation equilibrium}
\label{subsec:growth_fragmentation_application}

The last case we consider is growth--fragmentation equilibrium.
When the collision velocity is sufficiently high, dust aggregates no longer grow monotonically.
Instead, collisions produce fragments, and coagulation and fragmentation can establish an equilibrium mass distribution \citep[e.g.,][]{Tanaka96,Birnstiel11}.
In such a state, the mass distribution may be statistically steady, but the porosity evolution of the largest aggregates is much less clear.

Here, we focus on the compaction of the most massive aggregates in growth--fragmentation equilibrium.
The outcome of a fragmenting collision can vary widely.
In one extreme case, most monomer contacts may be destroyed, and the aggregate may be reset into much smaller fragments or even individual monomers.
In the opposite limit, a large remnant may survive and inherit part of the compressed internal structure.
The filling factor of the largest remnant is therefore a microphysical quantity that is not specified by the mass distribution alone.

To examine the most efficient possible compaction in this regime, we consider an idealized merge--compress--fragment cycle.
We assume that two aggregates of mass \(m\), located near the upper end of the mass distribution, collide with each other.
They first form a temporary merged aggregate with total mass \(2m\), which undergoes hit-and-stick void creation and subsequent collisional compression.
After fragmentation, we assume that the largest remnant has mass \(m\) and preserves the filling factor of the compressed temporary aggregate.
The remaining mass \(m\) is redistributed into smaller fragments.
Repeating this cycle keeps the characteristic mass of the largest aggregates fixed, while allowing us to estimate the maximum compaction attainable by repeated fragmenting collisions.

This idealized cycle can be implemented by applying the sticking-compression model described above.
We compute the hit-and-stick volume of the temporary \(2m\) aggregate, compress it using the effective compression energy, and then reset the mass of the tracked remnant to \(m\) while preserving the post-compression filling factor.
Although this is a strong assumption, it represents the most efficient limiting case for compaction in growth--fragmentation equilibrium.
The filling-factor evolution is obtained by repeating this cycle.

\begin{figure}[ht!]
\centering
\includegraphics[width=\hsize]{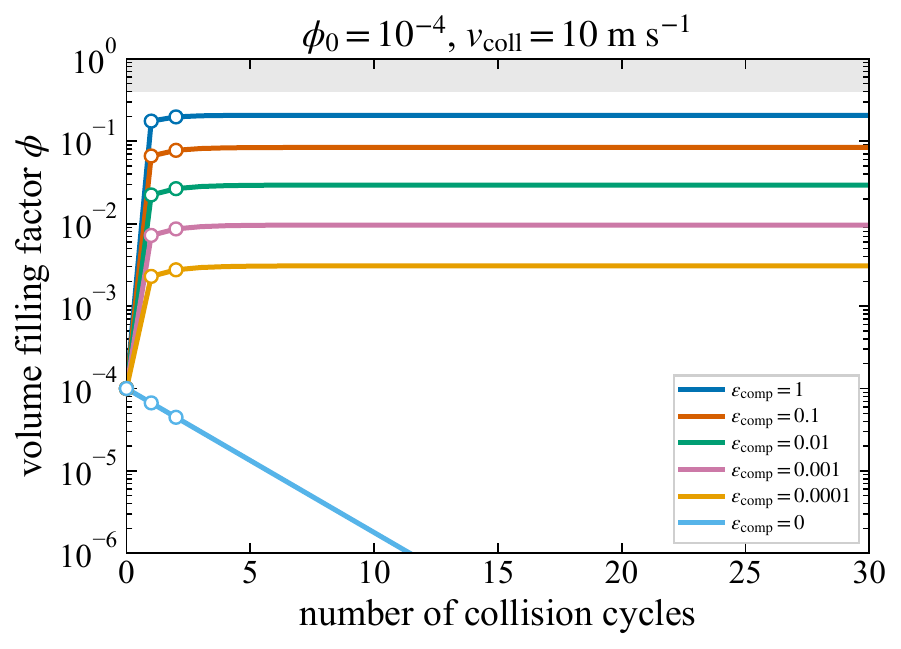}
\caption{
Evolution of the volume filling factor in the merge--compress--fragment toy model.
The initial filling factor is \(\phi_0=10^{-4}\), and the collision velocity is fixed at \(v_{\rm coll}=10~{\rm m~s^{-1}}\).
At each cycle, two equal-mass aggregates of mass \(m\) form a temporary hit-and-stick aggregate of mass \(2m\).
The temporary aggregate is then compressed using the effective compression energy \(\epsilon_{\rm comp}\max(E_{\rm imp}-3bE_{\rm roll},0)\).
After fragmentation, the largest remnant is assumed to return to mass \(m\) while preserving the filling factor of the compressed temporary aggregate.
The rapid convergence shows that the balance between void creation and collisional compression sets an equilibrium filling factor.
The tracked aggregate contains \(10^{12}\) monomers (\(m\simeq4\times10^{-3}\)~g), so that the threshold \(3bE_{\rm roll}\) is negligible.
The gray band is the same as in Fig.~\ref{fig:bounce_different_vcoll}.
}
\label{fig:merge_compress_fragment}
\end{figure}

Figure~\ref{fig:merge_compress_fragment} shows the evolution of the filling factor in the merge--compress--fragment toy model.
We adopt an initial filling factor \(\phi_0=10^{-4}\) and a constant collision velocity \(v_{\rm coll}=10~{\rm m~s^{-1}}\).
The filling factor rapidly approaches a nearly constant value because each cycle combines void creation by hit-and-stick growth and compression by the effective compression energy.
For constant \(v_{\rm coll}\) and constant \(\epsilon_{\rm comp}\), these two effects quickly reach a balance.

The equilibrium filling factor depends strongly on \(\epsilon_{\rm comp}\).
For \(\epsilon_{\rm comp}=1\), the aggregate reaches \(\phi\simeq 0.2\), while for \(\epsilon_{\rm comp}=0.1\) it reaches \(\phi\simeq 0.08\).
For \(\epsilon_{\rm comp}=0.01\), the equilibrium value is only \(\phi\simeq 0.03\), and for \(\epsilon_{\rm comp}\leq 10^{-3}\) it remains below \(10^{-2}\).
Thus, even in this highly efficient merge--compress--fragment limit, reaching \(\phi\sim 0.1\) requires a relatively large effective compaction efficiency.

This model should be regarded as an optimistic limiting case.
We assumed that the largest remnant after fragmentation has mass \(m\) and inherits the filling factor of the compressed temporary aggregate of mass \(2m\).
Real fragmentation may redistribute mass and porosity in a more complex way, and the largest remnant may not preserve the compressed internal structure.
Therefore, the results in Fig.~\ref{fig:merge_compress_fragment} should be interpreted as an estimate of the maximum compaction attainable in growth--fragmentation equilibrium, rather than as a detailed fragmentation model.

\section{Discussion}
\label{sec:discussion}

\subsection{Number of collisions in protoplanetary disks}
\label{subsec:collision_count}

We now estimate how many collisions dust aggregates can experience in protoplanetary disks.
This estimate is relevant both for repeated bouncing compaction and for growth--fragmentation equilibrium, because both scenarios require repeated collisions between aggregates of comparable size.
Here, we ignore radial drift, motivated by the possibility that dust aggregates are trapped in rings or pressure bumps.
Dust trapping in pressure maxima has been proposed as a way to retain millimeter-sized grains against rapid radial drift, and planet-induced or disk-structure-induced pressure bumps can naturally produce long-lived rings of large particles \citep[e.g.,][]{Pinilla12a,Pinilla12b}.
High-resolution ALMA observations have shown that annular substructures are common in protoplanetary disks, supporting the relevance of such trapping environments \citep[e.g.,][]{Partnership15,Andrews18,Huang18}.
We therefore estimate the number of collisions over fixed disk residence times.

For simplicity, we estimate the collision count for compact aggregates whose internal density is taken to be \(\rho_0\).
This assumption is not intended to represent the porosity evolution itself but is used only to estimate the order of magnitude of the collision count.
For an aggregate with radius \(a\) and internal density \(\rho_{\rm 0}\), the aggregate mass is
\begin{equation}
m
=
\frac{4\pi}{3}a^3\rho_0.
\end{equation}
In the Epstein regime, the Stokes number is written as
\begin{equation}
{\rm St}
=
\frac{\pi}{2}
\frac{\rho_0 a}{\Sigma_{\rm g}},
\end{equation}
where \(\Sigma_{\rm g}\) is the gas surface density.
The dust scale height is estimated as
\begin{equation}
H_{\rm d}
=
H_{\rm g}
\left(
\frac{\alpha}{\alpha+{\rm St}}
\right)^{1/2},
\end{equation}
where \(\alpha\) is the turbulent parameter and \(H_{\rm g}=c_{\rm s}/\Omega_{\rm K}\) is the gas scale height.
For the turbulent relative velocity between comparable-size aggregates, we use the order-of-magnitude estimate:
\begin{equation}
\Delta v_{\rm turb}
=
c_{\rm s}
\left(
\frac{\alpha{\rm St}}{1+{\rm St}}
\right)^{1/2}.
\end{equation}
These expressions are order-of-magnitude estimates based on standard turbulent stirring and relative-velocity models for dust particles in disks \citep[e.g.,][]{OrmelCuzzi07,YoudinLithwick07}.
The collision timescale is
\begin{equation}
t_{\rm col}
=
\frac{1}{n\sigma\Delta v_{\rm turb}},
\end{equation}
where \(n\) is the midplane number density and \(\sigma=4\pi a^2\) is the geometrical cross section for collisions between two equal-size aggregates.
The midplane number density is
\begin{equation}
n
=
\frac{\Sigma_{\rm d}}
{\sqrt{2\pi}H_{\rm d}m},
\end{equation}
where \(\Sigma_{\rm d}\) is the dust surface density.
Using these expressions, the collision time becomes
\begin{equation}
t_{\rm col}
=
\frac{\sqrt{2\pi}}{3}
\frac{H_{\rm d}\rho_0a}
{\Sigma_{\rm d}\Delta v_{\rm turb}}.
\end{equation}
Equivalently, substituting \(H_{\rm d}\) and \(\Delta v_{\rm turb}\), we obtain
\begin{equation}
t_{\rm col}
=
\frac{\sqrt{2\pi}}{3}
\frac{H_{\rm g}\rho_0a}
{\Sigma_{\rm d}c_{\rm s}}
\left[
\frac{1+{\rm St}}
{{\rm St}(\alpha+{\rm St})}
\right]^{1/2}.
\end{equation}
Since \(H_{\rm g}=c_{\rm s}/\Omega_{\rm K}\), this can also be written as
\begin{equation}
t_{\rm col}
=
\frac{\sqrt{2\pi}}{3}
\frac{\rho_0a}
{\Sigma_{\rm d}\Omega_{\rm K}}
\left[
\frac{1+{\rm St}}
{{\rm St}(\alpha+{\rm St})}
\right]^{1/2}.
\end{equation}
In this expression, the explicit dependence on \(c_{\rm s}\) cancels because both the dust scale height and the turbulent relative velocity are proportional to \(c_{\rm s}\) in the adopted approximations.

The number of collisions over a disk residence time \(t\) is therefore
\begin{equation}
N_{\rm col}
=
\frac{t}{t_{\rm col}}
=
\frac{3}{\sqrt{2\pi}}
\frac{\Sigma_{\rm d}\Omega_{\rm K}t}
{\rho_0a}
\left[
\frac{{\rm St}(\alpha+{\rm St})}
{1+{\rm St}}
\right]^{1/2}.
\end{equation}
Numerically, this can be written as
\begin{equation}
\begin{split}
N_{\rm col}
\simeq
9.5\times10^5
&
\left(
\frac{\Sigma_{\rm d}}{10~{\rm g~cm^{-2}}}
\right)
\left(
\frac{\rho_0}{1~{\rm g~cm^{-3}}}
\right)^{-1}
\left(
\frac{a}{1~{\rm mm}}
\right)^{-1}
\left(
\frac{t}{10^6~{\rm yr}}
\right)
\\
&\times
\left(
\frac{M_\star}{M_\odot}
\right)^{1/2}
\left(
\frac{r}{1~{\rm au}}
\right)^{-3/2}
\left[
\frac{
{\rm St}(\alpha+{\rm St})/(1+{\rm St})
}{
1.6\times10^{-6}
}
\right]^{1/2}.
\end{split}
\end{equation}
Here, \(M_\star\) is the stellar mass, and \(r\) is the orbital radius.
The Stokes number in this expression is
\begin{equation}
{\rm St}
\simeq
1.6\times10^{-4}
\left(
\frac{\rho_0}{1~{\rm g~cm^{-3}}}
\right)
\left(
\frac{a}{1~{\rm mm}}
\right)
\left(
\frac{\Sigma_{\rm g}}{1000~{\rm g~cm^{-2}}}
\right)^{-1}.
\end{equation}

For numerical estimates, we adopt
\begin{equation}
\alpha=10^{-2},
\quad
a=1~{\rm mm},
\quad
\rho_0=1~{\rm g~cm^{-3}}.
\end{equation}
We also use
\begin{equation}
T
=
100
\left(
\frac{r}{1~{\rm au}}
\right)^{-1/2}
{\rm K}
\end{equation}
and
\begin{equation}
\Sigma_{\rm g}
=
1000
\left(
\frac{r}{1~{\rm au}}
\right)^{-1}
{\rm g~cm^{-2}}.
\end{equation}
The dust surface density is parameterized as
\begin{equation}
\Sigma_{\rm d}
=
Z_{\rm d}\Sigma_{\rm g},
\end{equation}
and we take \(Z_{\rm d}=0.01\).

The adopted surface-density model is intended to represent a relatively massive disk or a dust-rich trapped region \citep[e.g.,][]{Ueda25}.
The turbulent parameter \(\alpha=10^{-2}\) is deliberately chosen as a high-side value, so the resulting collision counts should be interpreted as optimistic order-of-magnitude estimates.

\begin{figure}[ht!]
\centering
\includegraphics[width=\hsize]{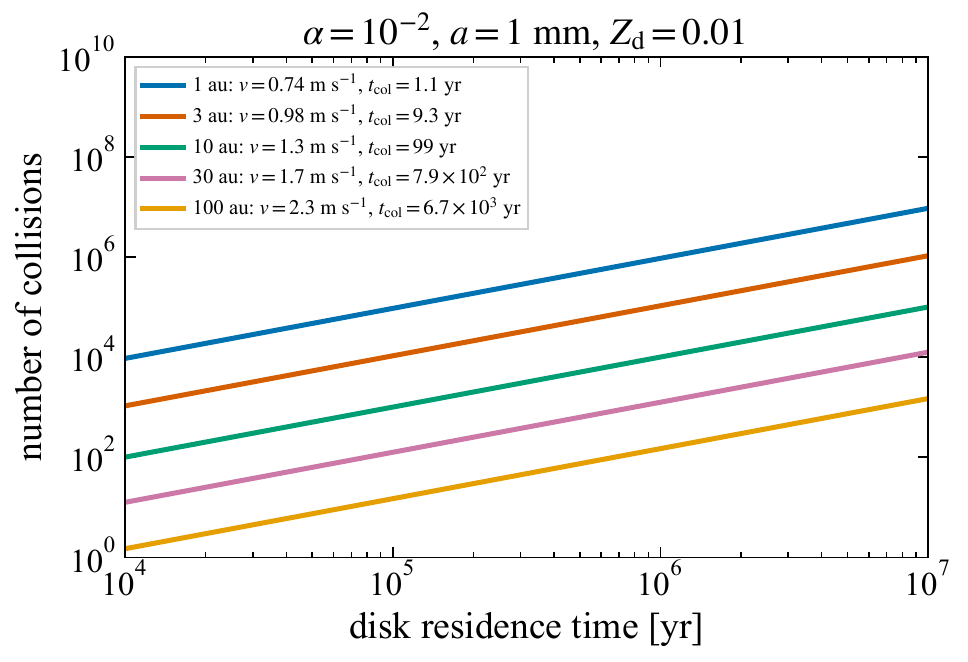}
\caption{
Number of collisions as a function of disk residence time for trapped aggregates at \(1\), \(3\), \(10\), \(30\), and \(100~{\rm au}\).
The turbulent relative velocity and dust scale height are estimated using \(\alpha=10^{-2}\).
We assume compact aggregates with radius \(a=1~{\rm mm}\), material density \(\rho_0=1~{\rm g~cm^{-3}}\), and dust-to-gas surface density ratio \(Z_{\rm d}=0.01\).
The disk model is \(T=100(r/1~{\rm au})^{-1/2}~{\rm K}\) and \(\Sigma_{\rm g}=1000(r/1~{\rm au})^{-1}~{\rm g~cm^{-2}}\).
Radial drift is ignored, corresponding to aggregates trapped in rings or pressure bumps.
}
\label{fig:collision_count_disk}
\end{figure}

Figure~\ref{fig:collision_count_disk} shows the resulting number of collisions as a function of disk residence time at \(1\), \(3\), \(10\), \(30\), and \(100~{\rm au}\).
The numerical values of the Stokes number, turbulent relative velocity, collision time, and number of collisions are summarized in Table~\ref{tab:collision_count_disk}.

\begin{table*}[ht!]
\caption{Collision properties of compact \(1~{\rm mm}\) aggregates in the fiducial disk model.}
\label{tab:collision_count_disk}
\centering
\begin{tabular}{c c c c c c c}
\hline\hline
\(r\) &
\({\rm St}\) &
\(\Delta v_{\rm turb}\) &
\(t_{\rm col}\) &
\(N_{\rm col}(10^5~{\rm yr})\) &
\(N_{\rm col}(10^6~{\rm yr})\) &
\(N_{\rm col}(10^7~{\rm yr})\) \\
\hline
\(1~{\rm au}\)   & \(1.6\times10^{-4}\) & \(0.74~{\rm m~s^{-1}}\) & \(1.1~{\rm yr}\)             & \(9.5\times10^4\) & \(9.5\times10^5\) & \(9.5\times10^6\) \\
\(3~{\rm au}\)   & \(4.7\times10^{-4}\) & \(0.98~{\rm m~s^{-1}}\) & \(9.3~{\rm yr}\)             & \(1.1\times10^4\) & \(1.1\times10^5\) & \(1.1\times10^6\) \\
\(10~{\rm au}\)  & \(1.6\times10^{-3}\) & \(1.3~{\rm m~s^{-1}}\)  & \(9.9\times10^1~{\rm yr}\)  & \(1.0\times10^3\) & \(1.0\times10^4\) & \(1.0\times10^5\) \\
\(30~{\rm au}\)  & \(4.7\times10^{-3}\) & \(1.7~{\rm m~s^{-1}}\)  & \(7.9\times10^2~{\rm yr}\)  & \(1.3\times10^2\) & \(1.3\times10^3\) & \(1.3\times10^4\) \\
\(100~{\rm au}\) & \(1.6\times10^{-2}\) & \(2.3~{\rm m~s^{-1}}\)  & \(6.7\times10^3~{\rm yr}\)  & \(1.5\times10^1\) & \(1.5\times10^2\) & \(1.5\times10^3\) \\
\hline
\end{tabular}
\tablefoot{We adopt \(\alpha=10^{-2}\), \(Z_{\rm d}=0.01\), \(\rho_0=1~{\rm g~cm^{-3}}\), \(T=100(r/1~{\rm au})^{-1/2}~{\rm K}\), and \(\Sigma_{\rm g}=1000(r/1~{\rm au})^{-1}~{\rm g~cm^{-2}}\).}
\end{table*}

The table shows that repeated collisional processing is efficient in the inner and middle disk if aggregates are trapped in pressure bumps.
At \(1\)--\(3~{\rm au}\), the number of collisions exceeds \(10^5\) over \(10^6~{\rm yr}\).
At \(10\)--\(30~{\rm au}\), aggregates can still experience \(10^3\)--\(10^4\) collisions over megayear timescales.
At \(100~{\rm au}\), the number of collisions is smaller, but it can still exceed \(10^2\)--\(10^3\) if aggregates remain trapped for \(10^6\)--\(10^7~{\rm yr}\).

The important implication is that the number of collisions can be large if aggregates are retained in rings or pressure bumps.
In the fiducial model, aggregates at \(1\)--\(3~{\rm au}\) can experience \(10^5\)--\(10^6\) collisions over \(10^6~{\rm yr}\), while the number decreases rapidly at larger orbital radii.
Thus, in the inner disk, the availability of repeated collisions is not necessarily the primary limitation for collisional compaction.
Instead, the limiting factor is the efficiency with which impact energy contributes to bulk compaction.
If \(\epsilon_{\rm comp}\) is as small as suggested by the Suyama model, \(\epsilon_{\rm comp}\lesssim10^{-3}\), even many collisions may fail to produce aggregates with \(\phi\sim0.1\).
On the other hand, if repeated bouncing or growth--fragmentation cycles convert a sufficiently large fraction of the impact energy into effective compression energy, the available number of collisions can be large enough to enable substantial compaction, especially in the inner disk.

\subsection{Repeated bouncing as an optimistic limiting case}
\label{dis:bouncing_condition}

The repeated-bouncing model in Sect.~\ref{subsec:repeated_bouncing_compaction} should be interpreted as an optimistic limiting case.
In that model, we assumed that aggregates can repeatedly rebound and that a fraction \(\epsilon_{\rm comp}\) of the impact energy is effectively converted into bulk compaction.
However, previous numerical simulations indicate that bouncing is unlikely to occur for very fluffy aggregates.

\citet{Wada11} showed that rebound is controlled primarily by the coordination number \(n_c\), namely the number of contacts per monomer.
Their simulations suggest that aggregates with \(n_c<6\) stick rather than rebound below the fragmentation threshold, and that this condition roughly corresponds to \(\phi\sim0.3\).
Aggregates formed by BCCA or by ballistic particle--cluster aggregation (BPCA), as well as aggregates compressed in earlier sequential-collision simulations, typically have smaller coordination numbers and do not rebound.
More recently, \citet{Oshiro25} find bouncing only for already compact aggregates with \(\phi\simeq0.4\)--0.5 and only within a finite range of collision velocities.
These results indicate that repeated bouncing is not a natural pathway starting from very fluffy aggregates. It can operate only after aggregates have already become sufficiently compact or mechanically coordinated.

The energy budget of bouncing simulations gives only an upper bound on \(\epsilon_{\rm comp}\).
\citet{Oshiro25} find that about \(90\%\) of the impact energy is dissipated during the compression phase, while only about \(10\%\) is stored as elastic energy and drives the rebound.
Since the compaction work is part of the dissipated energy, this gives \(\epsilon_{\rm comp}\lesssim0.45\) for each aggregate in a symmetric collision.
The actual value is likely smaller, because the dissipation occurs mainly through sliding near the contact surface and need not produce a net volume change. A direct estimate requires the change in the bulk filling factor per bouncing event, which has not yet been measured.
Thus, the values \(\epsilon_{\rm comp}=0.5\) and 1 in Figs.~\ref{fig:bounce_different_vcoll}--\ref{fig:repeated_bouncing_long_term} are optimistic upper limits, and repeated bouncing can compact aggregates efficiently only under favorable conditions.
Laboratory experiments show a qualitatively similar trend: very fluffy aggregates tend to stick, whereas more compact or surface-processed aggregates can rebound~\citep[e.g.,][]{Guttler10,Weidling12}.
Repeated impacts onto a wall can compact initially porous aggregates substantially, reaching an equilibrium filling factor of order \(\phi\sim0.3\)--0.4 \citep{Weidling09}.
However, such wall-collision experiments are closer to an upper-limit geometry than to equal-mass aggregate collisions, because a large fraction of the impact energy can be deposited into one aggregate.

\subsection{Sticking growth and inefficient recovery from very low filling factors}
\label{subsec:sticking_discussion}

We next consider sticking growth.
In Sect.~\ref{subsec:sticking_collisions}, we compared the Suyama model with a simplified energy-budget toy model.
The comparison shows that, once aggregates have reached very low filling factors during the initial hit-and-stick phase, recovering moderate filling factors by later sticking collisions is highly inefficient.

In the example shown in Fig.~\ref{fig:sticking_two_stage}, the aggregate first becomes extremely fluffy during the hit-and-stick phase.
After the collision velocity is increased, the Suyama model remains close to the low-efficiency toy-model curves.
Interpreted in terms of our energy-budget model, this implies that the effective compaction efficiency during sticking growth is very small, of order
\begin{equation}
\epsilon_{\rm comp}
\lesssim
10^{-3},
\end{equation}
or smaller for the adopted collision history.
Thus, most of the excess impact energy above \(3bE_{\rm roll}\) does not contribute to long-term bulk compaction.
This is a quantitative restatement, in terms of \(\epsilon_{\rm comp}\), of the result of \citet{Okuzumi12} that collisional compression in equal-size sticking collisions does not prevent the formation of highly porous aggregates.

This result is physically reasonable because sticking collisions involve both void creation and compression.
An energetic sticking collision first creates or modifies the void structure between the two colliding aggregates, and only a small fraction of the impact energy can contribute to bulk compaction.
Moreover, the Suyama model is based on head-on collisions, which should be relatively favorable for compression.
Oblique or offset collisions would likely convert more energy into tangential motion, rotation, and shear, making recovery from very low filling factors even more difficult.
This expectation is consistent with molecular-dynamics simulations including impact parameter and mass ratio, which show that head-on collisions are generally more favorable for compaction whereas offset collisions can produce elongated structures, rotation, stretching, and different fragmentation behavior \citep{PaszunDominik09}.
Continuum collision models calibrated against laboratory measurements also require compressive, tensile, and shear-strength prescriptions to reproduce the dynamical response of porous aggregates \citep{Guttler09,Geretshauser10,Meru13}.
Therefore, a single scalar impact energy is not sufficient to determine the final porosity; the fraction that contributes to bulk compaction must be treated as an effective outcome of the full collision dynamics.

These considerations imply that models that assume rapid collisional compaction after the hit-and-stick phase may overestimate the efficiency of porosity evolution.
Once aggregates have become extremely fluffy, sticking collisions alone are unlikely to erase the memory of the early hit-and-stick growth phase unless the effective compaction efficiency is much larger than that implied by the Suyama model.
This does not exclude efficient compaction in other collision regimes, such as fragmentation or bouncing, but it shows that the efficiency of bulk compaction must be specified or calibrated explicitly.

\subsection{Growth--fragmentation equilibrium}
\label{subsec:growth_fragmentation_discussion}

Finally, we consider growth--fragmentation equilibrium.
This regime has been studied mainly in terms of size distributions but much less in terms of porosity evolution.
Global dust-evolution models have included fragmentation, bouncing, mass transfer, or velocity distributions in various ways \citep[e.g.,][]{Birnstiel10b,Birnstiel12a,Zsom10,Windmark12a,Windmark12b,DominikDullemond24}.
These models show that bouncing and fragmentation barriers can strongly modify the size distribution, while rare low-velocity events or sweep-up growth can allow a small population of particles to grow beyond the main distribution.
However, such models generally require a prescription for the collisional outcome and do not directly determine the filling factor of the largest remnant from microphysics.
This is important because the largest aggregates may repeatedly merge, compact, fragment, and reassemble, and their final filling factor depends on how much impact energy contributes to bulk compaction during each cycle.

Our merge--compress--fragment toy model shows that the asymptotic filling factor is mainly controlled by the effective compaction efficiency \(\epsilon_{\rm comp}\).
In the simplified model, reaching \(\phi\sim0.1\) requires a relatively large effective compaction efficiency, roughly \(\epsilon_{\rm comp}\sim0.1\)--1.
In contrast, if \(\epsilon_{\rm comp}\lesssim10^{-3}\), as suggested by the Suyama-like sticking evolution, the same cycles remain too inefficient to produce moderately compact aggregates.
Thus, whether growth--fragmentation equilibrium can lead to \(\phi\sim0.1\) reduces to the question of what value of \(\epsilon_{\rm comp}\) is realized in fragmenting collisions.

At present, this quantity is not well constrained by microphysical simulations.
Microphysical simulations of fragmenting icy aggregates provide important constraints on critical collision velocities and fragment mass distributions \citep{Hasegawa21,Hasegawa23}.
These simulations are directly relevant to the growth--fragmentation equilibrium considered here, but the filling factor of the largest remnant has not yet been systematically measured.
This is the missing link for applying our energy-budget framework to fragmentation-dominated growth.
The tensile strength of aggregates increases steeply with the filling factor \citep{Tatsuuma19}, so that compacted parts of an aggregate are more resistant to disruption than fluffy parts \citep[see also][]{TatsuumaKataoka21}.
This may favor the survival of a compacted core as the largest remnant, although this remains to be tested by simulations.
Laboratory measurements further show that the tensile strength of granular materials depends strongly on composition, ranging over four orders of magnitude among organic materials \citep{Bischoff20}, so that the survival of compacted remnants may also depend on the material.
Future \(N\)-body simulations should therefore follow repeated fragmenting collisions and measure both the mass and filling factor of the largest remnant.
Such simulations would enable a direct estimate of \(\epsilon_{\rm comp}\) in growth--fragmentation equilibrium and clarify whether collisional processing alone can produce moderately compact aggregates.

\subsection{Comparison with fragmentation-compaction models}

At first sight, our conclusion may appear different from that of \citet{Michoulier24},
who find that compaction during fragmentation and bouncing can produce
millimeter-sized grains with filling factors of order \(\phi\sim0.1\).
This difference mainly reflects the treatment of the energy conversion during fragmenting collisions.
In their model, the kinetic energy remaining after subtracting the energy required for fragmentation is used to compact the surviving aggregate.
This corresponds to assuming a large effective compaction efficiency during fragmenting collisions.

This is not inconsistent with our results.
Our merge--compress--fragment model shows that \(\phi\sim0.1\) can be obtained if \(\epsilon_{\rm comp}\sim0.1\)--1.
The result of \citet{Michoulier24} can therefore be interpreted as a high-\(\epsilon_{\rm comp}\) fragmentation-compaction case.
The key uncertainty is whether real fragmenting collisions convert a large fraction of the remaining impact energy into bulk compaction of the largest remnant.
If this conversion is inefficient or if the largest remnant retains a fluffy outer layer even after its interior is compressed, the resulting aggregate may remain less compact than predicted by efficient fragmentation-compaction prescriptions.

\subsection{Effective compaction efficiency}
The effective compaction efficiency \(\epsilon_{\rm comp}\) is the key
uncertain quantity in the present framework.
It is not a material constant but depends on the collision geometry, mass
ratio, velocity distribution, internal structure, and remnant morphology.
Oblique or offset collisions are likely to reduce \(\epsilon_{\rm comp}\),
because more impact energy can be converted into translation, rotation,
shear motion, or fragment kinetic energy rather than bulk compaction.

The use of a single representative collision velocity is also an
idealization.
A velocity distribution can soften collisional barriers by enabling rare
collision outcomes \citep[e.g.,][]{Windmark12b}.
Since \(K_{\rm comp}\propto \epsilon_{\rm comp}v_{\rm coll}^2\),
high-velocity events may make an important contribution to compaction,
although extremely high-velocity tails are exponentially rare.

Existing efficient-compaction models can be interpreted in this way.
The high-mass-ratio model of \citet{Tanaka23} and the
fragmentation-compaction prescription of \citet{Michoulier24} correspond
to relatively high effective compaction efficiencies.
They are not inconsistent with our results. Rather, they represent cases
in which a large fraction of the relevant collision energy is converted
into compression.
The porosity-evolution model of \citet{Ormel07} also treated collisional compaction with an energy-based prescription, in which the degree of restructuring is determined by the impact energy relative to the rolling energy, following \citet{DominikTielens97}.
Our framework differs in that the energy cost of compaction is given by the \(\phi\)-dependent compressive strength, and the fraction of the impact energy used for compaction is made explicit as \(\epsilon_{\rm comp}\).
Whether such high efficiencies are realized in generic disk collisions
remains an open microphysical question.

\subsection{Other compression mechanisms}
\label{subsec:other_compression_mechanisms}
In this paper, we focused on collisional compression between comparable-size aggregates.
However, other compression mechanisms may also contribute to the porosity evolution of dust aggregates.
Static compression by gas ram pressure is one possibility, but it is inefficient for producing moderately compact aggregates \citep{Kataoka13b}.
For aggregates from submicron to meter sizes, gas ram pressure can increase the filling factor only up to \(\phi\sim10^{-4}\) and therefore cannot by itself explain aggregates with \(\phi\sim0.1\).
Self-gravity can compress aggregates much more strongly, but it becomes important only after the aggregate mass becomes comparable to that of planetesimals.
If such bodies are later disrupted, their fragments may provide a source of already compacted secondary dust \citep{Tatsuuma24}.

Another possible route is compression by sequential collisions with high mass ratios.
This process is related to mass-transfer or sweep-up growth scenarios, in which a large target grows by accreting smaller aggregates rather than by equal-mass sticking \citep[e.g.,][]{Dominik16,Tanaka23}.
As discussed in Sect.~\ref{subsec:tanaka_connection}, such collisions can compress aggregates much more efficiently than equal-mass collisions \citep{Tanaka23}, possibly up to filling factors of order \(\phi\sim0.1\).
Nevertheless, this mechanism also requires a specific collision environment.
A large target must experience many impacts by much smaller aggregates, while avoiding frequent comparable-mass collisions that would instead follow the inefficient equal-mass sticking behavior.
Whether such a high-mass-ratio collision sequence is realized in disk-scale dust evolution depends on the local size distribution, drift, turbulence, and trapping of dust aggregates.

Thermal processing can also modify aggregate porosity without requiring collisional compression.
Near snow lines, sintering can strengthen contacts between icy monomers and change the mechanical response and collisional outcome of aggregates \citep[e.g.,][]{Sirono11,Okuzumi16}.
Sintering may therefore help produce more compact or mechanically stronger aggregates, although it operates only in temperature ranges close to the sublimation temperatures of the constituent volatile species.
Another related possibility is direct growth by vapor deposition or condensation.
In this case, material supplied from the gas phase can grow icy particles or mantles, particularly near ice lines or after thermal outbursts, without following the same fluffy hit-and-stick pathway \citep[e.g.,][]{RosJohansen13,Ros19,RosJohansen24}.
Such condensation growth may produce relatively compact icy particles or mantles, but it requires specific thermodynamic conditions and a sufficient vapor supply.

Thus, gas ram pressure, self-gravity, high-mass-ratio sequential collisions, sintering, and condensation growth all provide possible routes to compaction or to the formation of compact solids.
However, none of these mechanisms trivially guarantees the formation of moderately compact aggregates in generic disk coagulation.

\subsection{Implications for disk observations}
\label{subsec:observational_implications}

Millimeter and submillimeter polarization observations have been interpreted as suggesting the presence of moderately porous aggregates in some protoplanetary disks.
At the same time, scattering and alignment models show that the inferred grain properties depend on opacity, aggregate structure, and dust scale height \citep[e.g.,][]{Yang16a,Stephens17,Hull18,Min16,Liu24}. The optical properties of porous aggregates also depend on their monomer size and structure \citep[e.g.,][]{TazakiDominik22}.
Thus, the filling factor inferred from observations should be interpreted together with the collisional history that could produce or preserve such porosity.
If such aggregates indeed have filling factors much larger than those produced by the initial hit-and-stick growth phase, some mechanism must erase the memory of the very fluffy early structure.
Our results indicate that simple sticking growth is inefficient for this purpose.
Once aggregates reach very low filling factors, the Suyama model implies that later energetic sticking collisions convert only a very small fraction of the impact energy into bulk compaction.
Thus, recovery from an extremely fluffy state by sticking collisions alone appears difficult.

This difficulty suggests that moderately compact dust grains observed in disks may not necessarily be direct descendants of primordial hit-and-stick aggregates.
One possible pathway is that fluffy aggregates first grow into larger bodies, such as planetesimals, where self-gravity or other large-scale processes compact the material.
A related possibility is that compact or moderately porous pebbles are incorporated into larger bodies and later recycled by disruption, as suggested by comet and planetesimal-formation arguments \citep[e.g.,][]{Blum17,Tatsuuma24}; see also \citet{Lorek18} for the porosity evolution of cometary building blocks.
Dust grains observed at later times could then include secondary fragments released from such compacted bodies.
In this picture, the porosity inferred from disk observations would reflect not only local dust coagulation but also the prior history of growth, compaction, disruption, and recycling of solids.

\section{Conclusions}
\label{sec:conclusions}

We introduced the compaction work as an energetic framework for quantifying collisional compaction of dust aggregates.
The compaction work is defined as the work required to compress an aggregate from one filling factor to another, evaluated as the work done against the compressive strength. It is dissipated rather than stored.
Using this quantity, we parameterized the effective compression energy as \(K_{\rm comp}=\epsilon_{\rm comp}E_{\rm imp}\), where \(\epsilon_{\rm comp}\) represents the fraction of impact energy that effectively contributes to bulk compaction.
We applied this framework to repeated bouncing, sticking growth, and growth--fragmentation equilibrium.
Our main conclusions are as follows.

\begin{enumerate}
\item
Repeated bouncing can, in principle, compact dust aggregates very rapidly.
Because the compressive strength is very small at low filling factors, aggregates quickly lose memory of their initial fluffy structure once repeated bouncing occurs.
However, this should be regarded as an optimistic limiting case, because very fluffy aggregates may not bounce in the first place and because the actual value of \(\epsilon_{\rm comp}\) may be much smaller than the idealized values adopted in the model.

\item
Sticking growth is inefficient at restoring moderate filling factors once aggregates have become extremely fluffy.
In the Suyama model \citep{Suyama12}, sticking collisions first create new voids and only partly compress the resulting aggregate.
When interpreted with our energy-budget model, the effective compaction efficiency during sticking growth is very small, typically \(\epsilon_{\rm comp}\lesssim10^{-3}\) for the collision history considered here.
Thus, energetic sticking collisions alone are unlikely to erase the memory of the initial hit-and-stick growth phase.

\item
Growth--fragmentation equilibrium provides a possible pathway to moderately compact aggregates but only if the effective compaction efficiency is sufficiently large.
In our idealized merge--compress--fragment model, reaching \(\phi\sim 0.1\) requires a relatively large effective compaction efficiency, roughly \(\epsilon_{\rm comp}\sim 0.1\)--1.
If \(\epsilon_{\rm comp}\) is as small as that inferred from the Suyama model, the filling factor remains far below \(\phi\sim 0.1\).

\item
The number of collisions available in protoplanetary disks can be large if aggregates are trapped in rings or pressure bumps.
In the favorable disk model considered here, compact \(1~{\rm mm}\) aggregates experience \(\sim10^6\), \(\sim10^5\), and \(\sim10^4\) collisions over \(10^6~{\rm yr}\) at \(1\), \(3\), and \(10~{\rm au}\), respectively.
Therefore, the limiting factor for collisional compaction is not necessarily the number of collisions but the efficiency with which impact energy contributes to bulk compaction.

\item
Future microphysical simulations should measure not only collision outcomes and fragment mass distributions but also the filling factor of the largest remnant after repeated collisions.
Such measurements would enable a direct estimate of \(\epsilon_{\rm comp}\) and clarify whether collisional processing alone can produce moderately compact aggregates in protoplanetary disks.
\end{enumerate}

\begin{acknowledgements}
We thank the anonymous referee for constructive comments that improved the manuscript.
This work was supported by JSPS KAKENHI Grant Numbers JP22J00260, JP22K03680, JP22KJ1292, and JP25K23408.
\end{acknowledgements}

\bibliographystyle{aa}
\bibliography{cite}

\end{document}